\documentclass[a4paper, 10pt, twocolumn]{article}
\usepackage[british]{babel}
\usepackage{microtype}
\usepackage{amsmath,amsfonts,amsthm}
\usepackage[svgnames,table]{xcolor}
\definecolor{GammaDarkGreen}{rgb}{0.113,0.278,0.2745}
\definecolor{GammaCharcoal}{rgb}{0.0706, 0.0706, 0.0706}
\definecolor{GammaRed}{HTML}{B71325}
\definecolor{GammaGreen}{HTML}{004846}
\usepackage{booktabs}
\usepackage{lastpage}
\usepackage{graphicx}
\usepackage{enumitem}
\setlist{leftmargin=*,itemsep=0.4ex,parsep=0ex,topsep=0.8ex,partopsep=0ex}
\setlist[itemize]{label=\color{GammaRed}$\triangleright$}
\usepackage{sectsty}
\chapterfont{\normalfont\Large\color{GammaRed}}
\sectionfont{\normalfont\Large\color{GammaRed}}
\subsectionfont{\normalfont\large\color{GammaCharcoal}}
\subsubsectionfont{\normalfont\normalsize\color{GammaGreen}}

\usepackage{subfig}

\usepackage{caption}
\DeclareCaptionLabelFormat{abbrevfig}{\color{GammaRed}Fig.\ #2}
\DeclareCaptionLabelFormat{abbrevtab}{\color{GammaRed}Tab.\ #2}
\usepackage[pdftex]{hyperref}
\pdftrailerid{}
\hypersetup{colorlinks=true,linkcolor=GammaDarkGreen,citecolor=GammaDarkGreen,filecolor=GammaDarkGreen,urlcolor=GammaDarkGreen}

\addto\extrasenglish{%
}

\usepackage{geometry}
\usepackage[utf8]{inputenc}
\usepackage[T1]{fontenc}
\IfFileExists{nimbusmononarrow.sty}{\usepackage{nimbusmononarrow}}{}
\usepackage{tgheros}
\usepackage{sansmath}
\usepackage{fancyhdr}
\usepackage{titling}

\newcommand{\authorstyle}[1]{{\large\color{GammaCharcoal}#1}}
\newcommand{\institution}[1]{{\footnotesize\itshape\color{GammaDarkGreen}#1\/}}

\pretitle{%
    \noindent
    \begin{minipage}[t]{0.63\textwidth}\vspace{20pt}
        \LARGE\color{GammaRed}
}

\posttitle{%
    \end{minipage}%
    \hfill
    \begin{minipage}[t]{0.33\textwidth}\vspace{-50pt}
        \raggedleft
        \includegraphics[width=\linewidth]{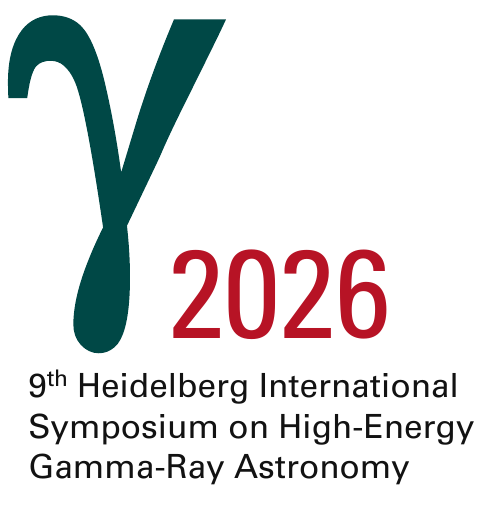}
    \end{minipage}%
}

\preauthor{\color{GammaDarkGreen}}
\postauthor{}
\predate{\begin{flushleft}\large\color{GammaRed}}
\postdate{\par\end{flushleft}}

\usepackage{lettrine}
\usepackage{xstring}
\newcommand{\initial}[1]{\lettrine[lines=2,findent=4pt,nindent=0pt]{\color{GammaRed}\emph{#1}}{}}
\newcommand{\lettrineabstract}[1]{\StrLeft{#1}{1}[\firstletter]\initial{\firstletter}\emph{{\StrGobbleLeft{#1}{1}}}}

\usepackage[backend=bibtex,style=numeric-comp,sorting=none,giveninits=true,citestyle=numeric]{biblatex}
\usepackage[autostyle=true]{csquotes}

\graphicspath{{./}{Figures/}}

\usepackage{amssymb}

\title{
    Spatially Dependent Multi-wavelength\\ Modeling of the SS~433 Jets
}

\author{
	\authorstyle{%
        T.~Fujiwara\textcolor{GammaDarkGreen}{\textsuperscript{1}},
        Y.~Inoue\textcolor{GammaDarkGreen}{\textsuperscript{2,*}},
        D.~Khangulyan\textcolor{GammaDarkGreen}{\textsuperscript{3,4}} and
        N.~Tsuji\textcolor{GammaDarkGreen}{\textsuperscript{5,6}}}
	\newline\newline
    {\footnotesize
        \textsuperscript{\color{GammaDarkGreen}1}\institution{Department of Earth and Space Science, Graduate School of Science, The University of Osaka, 1-1 Machikaneyama, Toyonaka, Osaka 560-0043, Japan.}\\
        \textsuperscript{\color{GammaDarkGreen}2}\institution{College of Systems Engineering and Science, Shibaura Institute of Technology, 307 Fukasaku, Minuma, Saitama 337-8570, Japan.}\\
        \textsuperscript{\color{GammaDarkGreen}3}\institution{Key Laboratory of Particle Astrophysics, Institute of High Energy Physics, Chinese Academy of Sciences, Beijing 100049, China.}\\
        \textsuperscript{\color{GammaDarkGreen}4}\institution{Tianfu Cosmic Ray Research Center, 610000 Chengdu, Sichuan, China.}\\
        \textsuperscript{\color{GammaDarkGreen}5}\institution{Institute for Cosmic Ray Research, The University of Tokyo, 5-1-5, Kashiwa-no-ha, Kashiwa, Chiba 277-8582, Japan.}\\
        \textsuperscript{\color{GammaDarkGreen}6}\institution{Interdisciplinary Theoretical \& Mathematical Science Center (iTHEMS), RIKEN, 2-1, Hirosawa, Wako, Saitama 351-0198, Japan.}\\
        \textsuperscript{\color{GammaDarkGreen}*}\institution{Speaker}
    }\\
}

\date{\today}
\newcommand{\website}{\href{https://plan.events.mpg.de/event/543/}{Proceedings of the 9th Heidelberg Gamma-Ray Symposium}}

\begin{document}
\sansmath\maketitle
\thispagestyle{fancy}

\lettrineabstract{The microquasar SS~433 drives mildly relativistic jets extending over tens of parsecs, and the recent LHAASO detection of gamma rays above 100~TeV has established it as one of the most compelling Galactic PeVatron candidates. Utilizing deep Chandra observations, we have also resolved the spatial and spectral structure of the nonthermal X-ray knots along the jets, and a subsequent proper-motion analysis has shown that the innermost knots are consistent with standing recollimation shocks, pointing to near-Bohm particle acceleration. Motivated by these advances, we revisit and substantially extend our earlier one-zone leptonic modeling. We present a spatially dependent, one-dimensional cosmic-ray transport model that self-consistently computes the nonthermal radiation along the jet axis from radio to ultra-high-energy gamma rays. Despite adopting a steady jet, the model reproduces a broad range of observations, including the energy-dependent morphology of the emission regions in both the X-ray and gamma-ray bands. We discuss the implications for the required acceleration efficiency and its relation to the Bohm limit, and show that a spatially dependent treatment is essential for understanding extreme Galactic particle accelerators such as SS~433.}

\section{Introduction}
SS~433 is a Galactic microquasar that drives mildly relativistic jets ($\simeq0.26c$; \cite{abell_margon_79,marshall+02}) extending over tens of parsecs. 
Nonthermal X-ray emission is observed along the jets beyond $\sim25$~pc from the binary, with bright knots such as the head (e0) and lenticular (e2) regions in the eastern jet \cite{safiharb+22,kayama+25}. 
TeV gamma rays from the jets were first detected by HAWC \cite{abeysekara+18} and later spatially resolved by H.E.S.S. \cite{hess+24}. 
The X-ray and TeV emission is commonly attributed to synchrotron and inverse Compton (IC) radiation, respectively, from the same multi-TeV electrons in the jets. 
With the detection of ultra-high-energy (UHE; $>100$~TeV) gamma rays by LHAASO \cite{lhaaso+25_5mq}, SS~433 has become one of the prime Galactic PeVatron candidates. 

Our earlier leptonic model of individual knots \cite{sudoh+20} reproduced the broadband spectra available at that time (see also \cite{kimura+20}). 
Deep Chandra observations then resolved the spatial and spectral structure of the nonthermal X-ray knots in the western jet \cite{kayama+22}, followed by spatially resolved X-ray \cite{kayama+25,tong+26} and TeV \cite{hess+24} studies of the jets. 
Beyond the spectra, further information on the large-scale jets has become available. 
A proper-motion analysis based on $\sim20$~yr of Chandra data showed that the X-ray knots are nearly stationary \cite{tsuji+25}. 
They are therefore likely standing recollimation shocks, where particles may be accelerated close to the Bohm limit. 
X-ray polarimetry with IXPE indicates a magnetic field with an ordered component along the jet axis around the eastern head \cite{kaaret+24,fan+26}, while no significant polarization is detected around the western head region \cite{kaaret+26}. 
Accounting for the spatially resolved profiles, together with these implications for the jet structure and the acceleration sites, requires extending the model to the whole jet. 

In this contribution, we model the transport of electrons along the jet in one dimension and compare the resulting nonthermal emission with these data. 
We focus on the eastern jet; the western jet and further details are presented in \cite{fujiwara+inprep}.

\section{Model and Results}
\label{sec:model_results}

\subsection{Electron transport in a steady jet}
We describe the eastern jet as a steady, one-dimensional flow along the projected distance $z$ from the binary, assuming a distance of $5.5$~kpc \cite{hjellming_johnston_81,blundell_bowler_04}. 
The jet is characterized by its cross section $A(z)$, velocity $v(z)$ and magnetic field $B(z)$. 
Relativistic electrons accelerated in the jet are advected outward while they cool. 
Their steady-state density per unit Lorentz factor $\gamma_e$, $\psi_e(z,\gamma_e)$, then satisfies
\begin{align}
    \label{eq:transport}
    \frac{1}{A}\frac{\partial}{\partial z}\left(Av\,\psi_e\right)
    &+ \frac{\partial}{\partial \gamma_e}\left[\left(\dot{\gamma}_e - \frac{\gamma_e}{3A}\frac{\mathrm{d}(Av)}{\mathrm{d}z}\right)\psi_e\right] \nonumber\\
    &= \dot{q}_{\rm inj}(z,\gamma_e),
\end{align}
where $\dot{\gamma}_e$ is the radiative loss rate, the second term in the bracket is the adiabatic change imposed by the flow, and $\dot{q}_{\rm inj}$ is the injection rate (see Eq.~\ref{eq:injection}). 
We neglect spatial diffusion, as the energy-dependent TeV morphology points to advection-dominated transport \cite{hess+24}; including diffusion near the Bohm limit does not change our results significantly (see \cite{fujiwara+inprep} for details). 

\begin{figure}
    \centering
    \includegraphics[width=\linewidth]{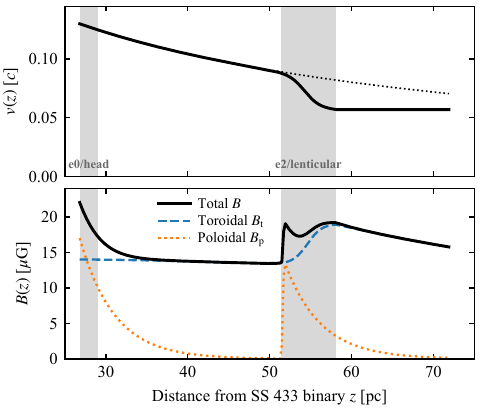}
    \caption{Adopted velocity (top) and magnetic-field (bottom) profiles of the eastern jet. 
    In the top panel, the solid line includes the additional deceleration across the e2/lenticular region, and the dotted line shows $v(z)$ without it. 
    Gray bands mark the regions defined in \cite{kayama+25}.}
    \label{fig:jet_profiles}
\end{figure}

We adopt phenomenological jet profiles. 
The cross section is given by $A(z) = (\pi R_0^2/2)\,[1+(z/z_{\rm e0})^2]$, with radius $R_0 = 4$~pc at the inner injection site $z_{\rm e0}$ (see below). 
As shown in Fig.~\ref{fig:jet_profiles}, the velocity decreases as $v(z) = v_0/(1+z/z_{\rm e0})$, where $v_0 = 0.26c$ is the measured launching speed \cite{abell_margon_79,marshall+02}, so that $v = 0.13c$ at $z = z_{\rm e0}$. 
The flow is decelerated further across the e2/lenticular region. 
The magnetic field, $B=(B_{\rm t}^2+B_{\rm p}^2)^{1/2}\lesssim 22~\mu$G, combines a toroidal component set by flux freezing, $B_{\rm t} \propto v^{-1}A^{-1/2}$, with a poloidal component $B_{\rm p}$ that is placed at each injection site and decays over a few parsecs. 
The poloidal component is motivated by the ordered field along the jet inferred with IXPE around the e0/head region \cite{kaaret+24,fan+26}. 
Our simplified jet model, however, does not reproduce the observed polarization quantitatively, which is left for future work. 

Electrons cool by synchrotron radiation and by IC scattering (see \cite{khangulyan+14}) on the same photon fields as in \cite{sudoh+20}. 
The cosmic microwave background and the far-infrared field account for about $60\%$ and $40\%$ of the IC flux at $E_\gamma > 0.8$~TeV. 
Interactions with gas can be ignored, because the kinetic power $L_{\rm jet}$ limits the density in the jet to $n_{\rm gas}\lesssim 2L_{\rm jet}/(m_p v^3 A)\sim10^{-4}~{\rm cm^{-3}}\,(L_{\rm jet}/10^{39}~{\rm erg\,s^{-1}})$. 

Since the X-ray knots are likely standing shocks \cite{tsuji+25}, we inject electrons at fixed positions $z_k$,
\begin{align}
    \label{eq:injection}
    \dot{q}_{\rm inj}(z,\gamma_e) &= \sum_k \frac{\delta(z-z_k)}{A(z_k)}\,\dot{Q}_k(\gamma_e), \nonumber\\
    \dot{Q}_k(\gamma_e) &\propto \gamma_e^{-2}\exp\!\left[-\left(\gamma_e/\gamma_{{\rm max},k}\right)^{2}\right],
\end{align}
for electron energies above $1$~GeV. 
The index is consistent with the spatially resolved X-ray observations \cite{safiharb+22,kayama+25}, and the cutoff shape is the one expected when synchrotron losses limit acceleration at a nonrelativistic shock \cite{zirakashvili_aharonian_07}. 
We place two injection sites, at the onsets of the e0/head and e2/lenticular regions \cite{kayama+25}: $(z_k\,[{\rm pc}],\,\gamma_{{\rm max},k}m_ec^2\,[{\rm PeV}]) = (26.8,\,2)$ and $(52.4,\,0.2)$ for $k={\rm e0}$ and ${\rm e2}$, respectively. 

We numerically solve Eq.~(\ref{eq:transport}) and compute the emission with \texttt{Naima} \cite{zabalza_15} (the complete parameter set is given in \cite{fujiwara+inprep}). 
To compare with each data set, we integrate the model emission over the sky region from which the data were extracted. 

\subsection{X-ray and TeV profiles}

\begin{figure}
    \centering
    \includegraphics[width=\linewidth]{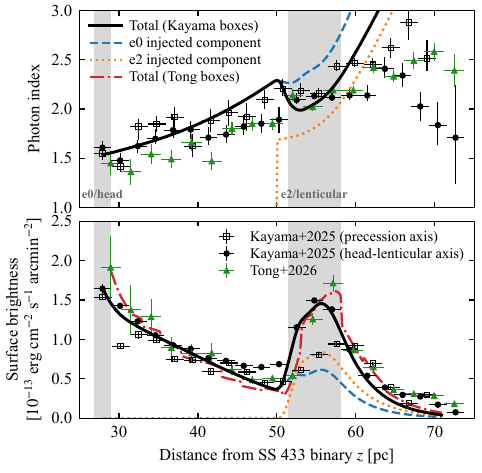}
    \caption{The $1$--$7$~keV photon index (top) and surface brightness (bottom) profiles of the eastern jet, compared with the XMM-Newton data \cite{kayama+25,tong+26}. 
    The black solid and red dash-dotted lines show the model profiles evaluated in the extraction regions of \cite{kayama+25} and \cite{tong+26}, respectively. 
    The blue dashed and orange dotted lines show the e0 and e2 injected components.}
    \label{fig:xray_profiles}
\end{figure}

Fig.~\ref{fig:xray_profiles} compares the $1$--$7$~keV photon index and surface brightness measured with XMM-Newton \cite{kayama+25,tong+26} with our model. 
Up to the onset of the e2/lenticular region ($z\lesssim50$~pc), the e0 injected component alone accounts for both profiles. 
The surface brightness declines and the photon index rises from about $1.5$ to $2.3$ as the electrons cool during advection, while the poloidal field concentrates the emission in the e0/head region. 
In the e2/lenticular region, the e0 injected component is no longer sufficient even with the enhanced magnetic field there (cf. Fig.~\ref{fig:jet_profiles}). 
The observed rebrightening and spectral hardening may therefore require the e2 injected component. 
Even with this additional injection, however, the predicted spectrum softens faster than observed at $z\gtrsim60$~pc, which may reflect our simple treatment of the e2 injection or systematic effects in the faint outer region, such as thermal contamination. 

\begin{figure}
    \centering
    \includegraphics[width=\linewidth]{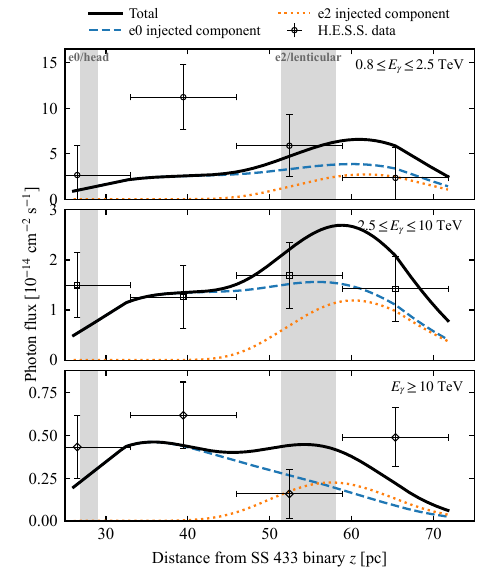}
    \caption{The TeV photon-flux profiles of the eastern jet in three energy bands, compared with the H.E.S.S. data \cite{hess+24}. 
    The horizontal bars of the data points indicate the spatial bin width of $0.135^\circ$. 
    The black solid line shows the model IC flux, and the blue dashed and orange dotted lines show the e0 and e2 injected components.}
    \label{fig:vhe_profiles}
\end{figure}

The same electrons produce the TeV IC emission. 
Fig.~\ref{fig:vhe_profiles} compares the model photon-flux profiles in three energy bands with the H.E.S.S. data, after smoothing them with a Gaussian kernel matched to the H.E.S.S. point spread function in each band \cite{hess+24}. 
The e0 injected component is much flatter below $10$~TeV than above $10$~TeV, where it peaks near $36$~pc and then declines, because higher-energy electrons cool over shorter distances. 
The e2 injected component peaks at $z\sim60$~pc and accounts for $\sim 25\%$ of the flux. 
As a result, the total flux peaks just beyond the e2/lenticular region below $10$~TeV and is nearly flat above $10$~TeV. 
These profiles are broadly consistent with the data, given their large uncertainties. 
The two injection sites required by the X-ray profiles are thus compatible with the TeV data as well. 

\subsection{Spectral energy distributions}

\begin{figure}
    \centering
    \includegraphics[width=\linewidth]{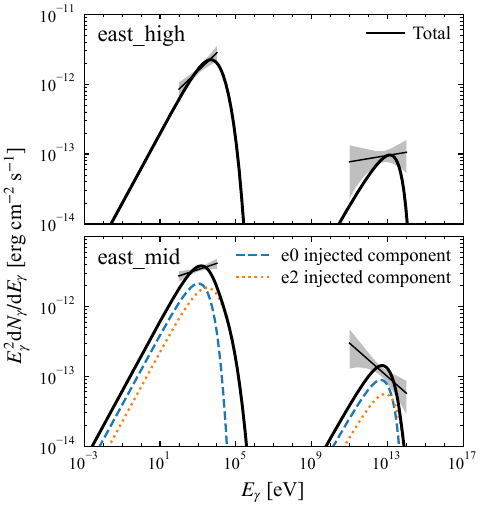}
    \caption{The SEDs in the H.E.S.S. circular regions \texttt{east\_high} (top) and \texttt{east\_mid} (bottom) \cite{hess+24}. 
    The thin black solid lines with gray bands show the best-fit power-law spectra, while the other lines are the same as in Fig.~\ref{fig:vhe_profiles}.}
    \label{fig:region_seds}
\end{figure}

Fig.~\ref{fig:region_seds} shows the spectral energy distributions (SEDs) in the two circular regions of radius $0.07^\circ$ defined by \cite{hess+24}, which are placed at the emission centroids above $10$~TeV (\texttt{east\_high}) and at $2.5$--$10$~TeV (\texttt{east\_mid}). 
Our model is consistent with the X-ray and TeV spectra in both regions. 
In \texttt{east\_mid}, which covers the e2/lenticular region, the e2 injected component contributes an X-ray flux comparable to that of the e0 injected component but peaks at a higher energy, while the total TeV flux remains within the observational uncertainty. 

\begin{figure}
    \centering
    \includegraphics[width=\linewidth]{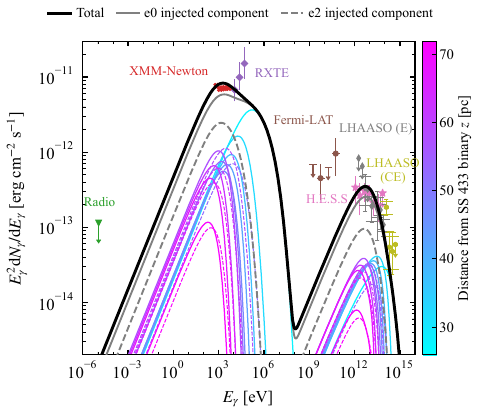}
    \caption{The SED of the whole eastern jet, with multiwavelength data from the literature for reference. 
    The thick black solid line shows the model SED of the whole jet, and the gray solid and dashed lines show the e0 and e2 injected components. 
    The colored solid and dashed lines show the same components in each $\sim5$~pc-wide spatial bin, whose center is indicated by the color bar. 
    The data are taken from the radio observation (upper limit; see \cite{hess+24}), XMM-Newton \cite{tong+26}, RXTE \cite{safiharb_petre_99}, \textit{Fermi}-LAT \cite{sun+26}, H.E.S.S. \cite{hess+24}, and LHAASO (the eastern, E, and central extended, CE, sources; \cite{lhaaso+25_5mq}).}
    \label{fig:global_sed}
\end{figure}

Fig.~\ref{fig:global_sed} shows the SED integrated over the whole eastern jet ($26\lesssim z\lesssim72$~pc), together with the SEDs of $\sim5$~pc-wide spatial bins. 
The multiwavelength data are shown for reference, as their extraction regions differ between data sets. 
The SEDs of the spatial bins illustrate the cooling of the advected electrons, and the UHE emission is produced within $\sim10$~pc of the injection sites. 
The power injected into electrons above $1$~GeV is $L_e = 1.1\times10^{36}~{\rm erg\,s^{-1}}$. 

The \textit{Fermi}-LAT data in Fig.~\ref{fig:global_sed} correspond to the East excess, a tentative ($\sim4\sigma$) GeV source near the eastern jet found in $17$~yr of data \cite{sun+26} (see also \cite{coban+26}). 
While our model is consistent with the radio upper limit and with the X-ray and TeV data, its GeV flux is more than an order of magnitude below that of this excess. 
This is the case even though the model SED is integrated over the whole jet, a region larger than the East excess, which is displaced from the e2/lenticular region.

\section{Discussion and Conclusion}
\label{sec:discussion}
We have presented a one-dimensional electron transport model for the SS~433 jets, focusing on the eastern side. 
Although it neglects spatial diffusion, the model with two injection sites is broadly consistent with the X-ray and TeV data. 
This suggests that diffusion in the jet is slow, as expected when the scattering of particles is close to the Bohm limit. 
If diffusive shock acceleration (e.g., \cite{drury_83}) operates in the same regime and is limited by synchrotron losses, the maximum electron energy is
\begin{equation}
    \label{eq:emax}
    \gamma_{\rm max}m_ec^2 \sim 2~{\rm PeV}\;\eta_g^{-1/2}\left(\frac{v_{\rm u}}{0.26c}\right)\left(\frac{B}{20~\mu{\rm G}}\right)^{-1/2},
\end{equation}
where $\eta_g$ is the ratio of the particle mean free path to the gyroradius ($\eta_g=1$ at the Bohm limit) and $v_{\rm u}$ is the upstream velocity. 
The cutoff adopted at e0 corresponds to $\eta_g\sim1$, and the resulting IC emission extends into the UHE band (Fig.~\ref{fig:global_sed}). 
Such leptonic UHE emission is not expected from a simple one-zone fit \cite{lhaaso+25_5mq}, and may affect the interpretation presented there (see \cite{fujiwara+inprep} for details). 

Our model does not account for the GeV East excess (Fig.~\ref{fig:global_sed}). 
If this excess is IC emission from the same electron population producing the TeV emission, as proposed in \cite{sun+26}, these electrons may accumulate around the GeV-emitting region for much longer than the advection time in our model. 

The electron power in our model, $L_e\sim10^{-3}L_{\rm jet}$ for $L_{\rm jet}=10^{39}~{\rm erg\,s^{-1}}$ (e.g., \cite{marshall+02}), is more than an order of magnitude smaller than in our earlier model \cite{sudoh+20}, because the emitting region considered here is much larger. 
In addition, the comparison with the X-ray and TeV profiles constrains the velocity and magnetic field of the jet and the locations of the injection sites, which are not accessible to one-zone or single-knot models. 
A spatially dependent treatment is therefore essential for understanding extreme Galactic particle accelerators such as SS~433.

\printbibliography[title={References}]

\end{document}